\documentclass[11pt,a4paper]{article}

\usepackage[utf8]{inputenc}
\usepackage[T1]{fontenc}
\usepackage[margin=1in]{geometry}
\usepackage{amsmath,amssymb,amsfonts}
\usepackage{graphicx}
\usepackage{booktabs}
\usepackage{authblk}
\usepackage{natbib}
\usepackage[colorlinks=true,linkcolor=blue,citecolor=blue,urlcolor=blue]{hyperref}

\setcitestyle{authoryear,open={(},close={)},citesep={;},aysep={,},yysep={,}}

\title{Consciousness in the Light of a Theory of Brain Function} 

\author{
  Christoph von der Malsburg\\
  \small Frankfurt Institute for Advanced Studies, Frankfurt, Germany\\
  \small Institute for Neuroinformatics, UZH / ETH Zurich, Switzerland \\
  \small Centre for Artificial Intelligence, Winterthur, Switzerland
}

\begin{document}
\maketitle
\begin{abstract}

This conceptual article argues that consistency is a central principle of brain function and a bridge between neural activity and consciousness. Drawing on the Cooperative Net Architecture, it describes how mutually supportive neural patterns can stabilize representations, link sensory information across modalities, and connect perception with action and behavioral goals. It proposes that consistency helps explain three features often associated with consciousness: coherence, as brain activity forms an integrated whole; intentionality, as internal representations mirror structure in the world; and purpose, as a behavioral drive system organizes activity around goals that support the organism’s persistence. The article applies this framework to meaning, sentience, subjectivity, free will, and the possibility of machine consciousness. It argues that current large language models lack the recurrent cooperative connections, embodied interaction, and enduring drives required for the proposed form of functional competence. The account treats consciousness as arising from the organization of brain function rather than as a separate fundamental property, while presenting consistency as a common principle shaping stable structures in both brains and the wider world.

\end{abstract}


\section{Introduction}

Functionalism, full functional competence of the brain,
  plays an important role in the discussion of consciousness.
Can there be functionality without consciousness \cite{Searle1980}?
If not, would a fully functional artificial entity be conscious \cite{Bach2026}?
This discussion risks to be empty speculation
  in the absence of clearer ideas about what functionality actually is.
I will discuss a number of basic requirements for the function of the brain:
  reliability in the presence of unreliable components,
  intentionality - accurate reflection of the world in the mind,
  and purpose - the control of behavior in the service of goals.
For the sake of concreteness I will base the discussion on the
  Cooperative Net Architecture (CNA) \cite{Malsburg2018, Malsburg2022, Sager2026},
  a theory of brain function in \textit{statu nascendi} that bridges from the neural to the functional level.
The CNA and my discussion here are dominated by a central hypothesis:
  the functionality of the brain and its relation to the world are dominated
    by the constraint of consistency.
After introducing that constraint and the role it plays for the function of the brain
  I will discuss how functionalism, thus formulated, reflects on issues of consciousness.

\section{Consistency}

The brain is to be understood as part of a material world that is
  inspired by an immaterial Platonic universe of forms.
This universe can only be captured by its influence on matter.
Take matter as a network of interacting elements
  that are described by state variables (position, momentum, spin etc.) and interact by forces.
We live in a structured world, 
  in which there exist certain configurations of elements whose states and inter-element forces
  are dynamically stabilized by forming a consistent system.
Of all possible configurations of a material system those that are thus stabilized form a minuscule subset.
The essence of a consistent configuration is immaterial and
  can be implemented in various material media.

Periodic crystal lattices of minerals are an example of the effect of the universe of forms on matter.
  When the temperature of the melt of a mineral decreases,
  molecules come more and more under the influence of mutual forces
  until they get confined to a lattice of points.
In spite of thermal movement, each molecule is held close to a lattice point
  by an arrangement of forces exerted by its neighbors,
  and these neighbors in turn are tied to their position by theirs.
The stability of the whole lattice is due to the
  consistency of the configuration of positions and forces.
There is a finite number of possible such lattice types and they have long since
  been classified mathematically \cite{Boisen2018}.
Any of the lattice types can be occupied by a range of different
  species of molecules.
Perfectly periodic crystals are a rarely realized,
  but all materials owe their solidity to the consistent configuration
  of their molecules' positions and mutual forces.
That the world contains regular structures in spite of its fundamentally chaotic dynamics
  is due to the existence of consistent configurations which,
  as soon as dynamics comes near to one of them it is stabilized by it.
To describe this phenomenon one speaks of self-organization  \cite{Cross1993, Prigogine1985, Haken2012}.

The conviction that there is a universe of consistent forms
  is most prevalent among mathematicians, see e.g., \cite{Hardy1940, Penrose1994}, ch. 8,
  who feel that the structures they describe have nothing arbitrary about them and
  existed even before they were ever looked at.
Once you start to take square roots of negative numbers seriously
  and play with their algebra,
  once you come up with the four simple rules that define a group,
  you are led step by step to discover a beautiful and infinitely rich realm of mathematical structure.
The consistency of which mathematicians speak,
  the absence of contradiction in the webs of deductive chains that establish a mathematical field,
  seems different to that physicists see as basis for dynamical stability,
  but the "unreasonable effectiveness of mathematics in the natural sciences" \cite{Wigner1960}
  points to a fundamental relation.
And, after all, mathematical structure is the result of dynamical stabilization
  of neural configurations in mathematicians' brains.

Biology abounds with intricate structures that are stabilized against disturbances
  by layers of feed-back loops, as is particularly evident in ontogenesis.
Certain forms and transitions of form appear again and again
  \cite{Thomson1917, McGhee2011, Morris2003, Levin2026}
  stabilized as consistent configurations.
The consistency I mentioned so far concerned simultaneous structures,
  in which logical deductions or  forces act without or negligible delay.
For life, however, consistency has to structure, in addition,
  trajectories of states over long time intervals to
  constitute the life history of individual organisms,
  the essence of life being persistence of structure through time.
The problem is that earlier decisions have consequences for later events,
  but due to the temporal asymmetry of causality
  they cannot be made consistent with later events through recurrent interaction.
Life solves the problem by formulating itself in terms of periodicity.
  As soon as there are structures that can reproduce themselves in time
  the selection of random mutations can improve reproductive success.
Thus, later events in earlier periods can influence earlier decisions in later periods.
An important result of this mechanism is that the ultimate goal of life forms, preservation of structure,
  gets supported by auxiliary purposes like avoiding death, sensing the environment, collecting energy
  or getting social support.
In organisms, all these goals and the strategies to achieve them are 
  implemented by innate drives, which form an intertwined, consistent network of mutual support.
Different species have different life histories,
  but each of them is structured by patterns that are consistent within themselves
  and with the organism's environmental niche.
The evolution of life strategies is inspired by a structured universe of consistent forms
  as can be seen from frequent convergence to the same life styles \cite{Morris2003}.

In early stages of Life it took trial and error to develop behavioral strategies.
However, as soon as animals had acquired brains another possibility arose:
  the simultaneous symbolic representation of whole event trajectories,
  which permits the planning of sequences in which
  earlier actions can be made consistent with later desired outcomes
  by direct dynamical interaction unencumbered by the causality constraint.
This capability can be observed to some extent in animals \cite{Gruber2019}
  but is fully exploited in human individuals and especially in human society.

\section{Consistency in the Brain}

In physics, consistency is generally identified with dynamical stability,
  in mathematics it is absence of contradiction in networks of deduction
  and in biology it is,
  in addition to dynamical stability,
  to be understood in terms of actions and processes
  that serve the ultimate goal of preserving structure.
What could consistency mean in the brain?
Let me use the metaphor of a jigsaw puzzle.
Once put together, the puzzle is a holistic entity.
Every of its pieces is held in place by unique fittings to its neighbors.
The individual piece owes its admission and its place to the whole
  while the whole is constituted by the pieces;
  the patterns printed on the pieces obtain their meaning from the context of the whole,
  and the whole pattern is a composite of the pieces' pattern fragments.
Now imagine a generalization.
Each position of the array is occupied by a large set of different pieces one of which can be activated
  at a given time;
  furthermore the fittings of these pieces admit not just a unique neighbor
  but a small range of them;
  and a consistent configuration is created by activating one piece per position
  such that all neighbors fit each other.
Given the fittings are structured appropriately,
  the generalized jigsaw puzzle will admit a very large multiplicity of possible consistent composites.
For a composite to be consistent, all of its fittings must be of the permitted kind.

\begin{figure}[h!]
\begin{center}
\includegraphics[width=10cm]{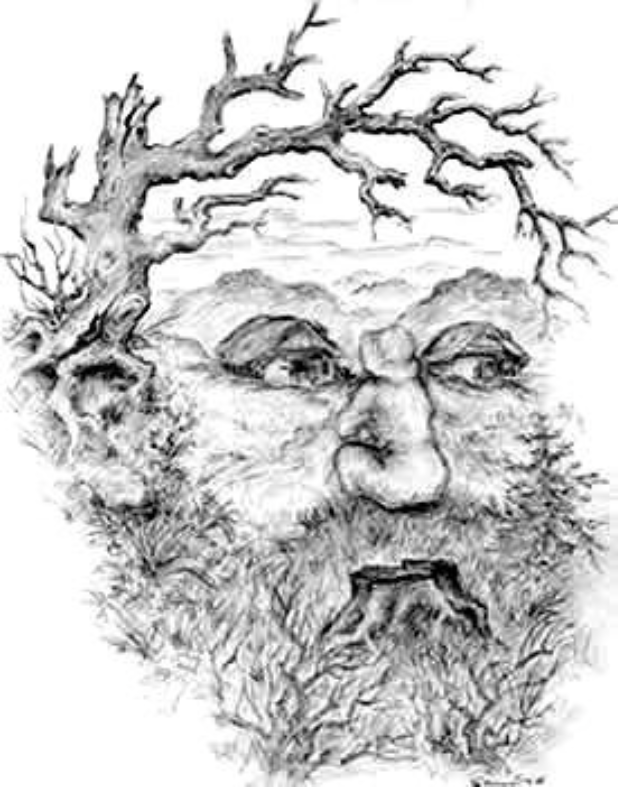}
\end{center}
\caption{Holism of a Gestalt.
The first impression one gets of this picture is that of a face. 
This is due to the activation and imposition of an abstract face schema.
The interpretation of local textures is constrained by consistency with each other
  and with the face schema that organizes the whole.
The whole overrides local interpretations and
attributes meaning to the parts, while
it is itself constituted by the parts.}\label{fig:1}
\end{figure}

Let's interpret the function of primary visual cortex in terms of the puzzle metaphor.
Local puzzle pieces represent small patches of visual texture.
Early in life, the puzzle is structured by exposure to natural images,
  which generates puzzle pieces to represent local visual textures that repeat with statistical significance,
  and the fittings between neighboring pieces are made to reflect the probability
  with which neighboring textures appear within image regions that correspond to coherent objects.
Once the puzzle is thus generated it is able to 
  extract coherent figures from sensory input, an ability referred to as the Gestalt phenomenon \cite{Wagemans2012}.
This mechanism segments whole scenes into coherent forms, see Figre 1,
  and can deal with the great variance of never-recurring individual patterns.

In the jigsaw puzzle metaphor's neural version \cite{Malsburg2018, Malsburg2022, Sager2026}, 
  puzzle pieces are net fragments,
  smaller or larger sets of neurons that support each other by excitatory connections.
They are called fragments because their activity can only be stable
  as part of whole networks of mutual support,
  as `cooperative nets' or simply `nets.'
Afferent (sensory) signals activate a subset of an area's%
\footnote{The term area refers to anatomically distinguishable regions of cerebral
  cortex but should be taken here more generally as a densely connected brain region.} neurons,
  of which, however, only a fraction survives a periodically rising imposed inhibition,
  leaving active only those neurons that are supported by
  the excitation of a sufficient number of other neurons that are currently also  activated by afferent signals,
  while all neurons that don't have sufficient support from within the area are silenced.
In this way, sensory areas extract from the stream of incoming signals
  subsets which together form coherent patterns --gestalts--
  and represents them as nets.
Coherent are those patterns in the sense of being composed of overlapping
  net fragment-represented pattern fragments.
As neural activity patterns, cooperative nets are stable due to the consistency of their connectivity pattern,
  but also the synaptic connectivity patterns that form the basis for cooperative nets
  are, on a much slower time scale, dynamically stable under synaptic plasticity
  as consistent basis of net formation.

That a fixed connectivity pattern in the primary visual cortex suffices to
  extract and represent the infinite variety of visual patterns
  that reflect coherent material objects
  is possible only because the surface structure of material objects
  and the optical mechanisms that reflect them
  are powerfully constrained by consistency.
As current generative artificial intelligence systems show \cite{rombach2022},
  the structure of actually occurring visual patterns
  can be picked up without imposing consistency constraints within the AI system itself.
In distinction to the electronic circuits of computers
  the neural tissue of the brain is, however, not reliable enough
  to accumulate and hold statistical information over long stretches of learning
  without stabilizing connectivity structure dynamically, which implies consistency constraints.
Besides this somewhat superficial reason, the brain's reliance on dynamical stabilization
  and the consistency constraints that come with it are of fundamental significance.
They allow the brain to second-guess external structure,
  permitting it to learn to represent the structure of the environment from few examples
  and, moreover, to be able to spontaneously create new structure.

Sensory patterns are highly variable.
The mechanism just described can extract and represent them,
  but before their structure can be  brought in relation to each other across time
  and made sense of in the light of behavioral goals
  they have to be abstracted, that is, reduced to schematic, invariant form,
  the conceptual core of schema theory \cite{Rumelhart2017}.
This reduction has to rely on a structural relationship between abstract and concrete
  versions of a pattern.
Assuming that both, abstract schema and concrete instance,
  are represented by cooperative nets
  it seems natural that the relation between them is established
  by a neural mapping, a set of activated connections,
  that connects elements of the same type in the two nets
  under preservation of connectivity structure \cite{Lades1993, Olshausen1993, Arathorn2002, Wolfrum2008}.
Neural mappings between schema and instance nets run both ways,
  forward to activate the invariant schema that interprets the sensory pattern,
  backward to help form the net to represent the perceived gestalt.

A given sensory pattern in general gives rise to several alternative abstractions.
A visual object, for instance, can be interpreted in terms
  of form, color, texture, movement, position, or size (intrinsic size / distance).
In its entirety it is perceived as represented by a composite net
  made up of the net in primary visual cortex, the various abstract schema nets
  and the mutual mappings between them.
When the perspective on the object changes due to ego motion,
  the mappings between the sensory pattern and the invariant schemata change.
These changes can, however, be predicted from the motor commands.
The certainty with which we perceive the scene in front of our eyes
  derives from the accuracy with which sensory changes
  are predicted by these sensori-motor circuits,
  circuits which are formed early in development
  as consistent connectivity patterns between the sensory and motor signals
  and the mappings between variant and invariant representatons.

Concrete sensory objects and scenes are embedded in a tall tower of abstractions.
The higher the level, the larger the scope of generalization,
  that is, the wider the range of concrete examples that conform to the abstraction.
The formation of new schemata is difficult:
  if many examples of a schema are given,
  the essence of it can be extracted by the statistical extraction of repeating structure,
  but the collection of examples needs the schema.
In human cultural evolution, new schemata arise rarely and are taught to individuals.

High within the abstraction hierarchy (not necessarily the top) sit 
  the schemata that define and control behavior \cite{Zupanc2010, Wilson1975}.
In the absence of a better term I will refer to them collectively as `drive center' or simply as `drive.'
Behavioral control schemata can get active spontaneously or in
  response to processes in the body,
  or they are activated by external trigger signals.
The central drive dominates the brain's activity
  by powerfully guiding attention
     (perhaps by mechanisms as described in \cite{Batista-Brito2018})
  and by inciting us to search for appropriate scenes (``appetitive behavior").
Behavior control schemata have been created by evolution,
  complete with connectivity to simple sensory and action patterns 
    that can generate first engagements,
  while in the course of development they are differentiated
  and form the complex amalgamate that defines our personality \cite{Malsburg2026}.
Behavior control serves the ultimate purpose of life, procreation,
  mediated, again, by auxiliary goals.
Behavioral control in its entirety is structured
  so as to make sense in the light of later outcome
  and organize the individual's life history as one consistent whole.

\section{Light thrown on fundamental questions regarding consciousness}

\subsection{Coherence}

A dominant theme in currently discussed theories of consciousness is coherence.
In \cite{Malsburg1997} I just proposed coherence in terms of subject matter as the essence of consciousness,
  without specifying mechanisms to achieve it and without indicating 
  how neural activity could express meaning.
According to Global Workspace Theory \cite{Baars1998} the brain's modalities
  cohere by communicating through a kind of blackboard 
  from which they receive their within-brain input and to which 
  they take turns to write contents.
Integrated Information Theory \cite{Tononi2004}
  essentially states that interactions between modalities constrain each others' states,
  thus turning the system state into one whole.

In the view of the theory presented here, the state of the brain is one holistic entity,
  constrained to consistency of active net fragments acting as puzzle pieces.
Different modalities are tied together into one whole
  by puzzle pieces that straddle modalities and confine 
  the system state to a trajectory that maintains consistency:
  to predict changes in sensory modalities requires information on commands issued by motor modalities,
  to generate motor commands requires information on the current purpose,
  to define the purpose requires information on the current situation that is described in the
  sensory modalities and on memory content of previous activities, and so on.
The net active in one modality powerfully constrains the choice of net fragments
  in the others to those that together fit into a whole,
  constraining activity patterns to a minuscule subset of those that could occur without this constraint.
As sensory and motor signals reach out into body and world,
  consistency is also required with the environment with which the brain is interacting.

\subsection{Intentionality}

How is it possible that brain states mirror the structure of the surrounding scene
  and how can a finite set of puzzle pieces, of net fragments, capture
  the infinite variance of scenes we are immersed in?
Apparently a potent bias \cite{Geman1992} is tuning the brain to the world we live in.
Such tuning is necessary for a system to be able to learn efficiently \cite{Wolpert1996}.
Now, as argued, the bias has the form of a consistency constraint
  imposed by the condition of stability of neural and synaptic dynamics
  in spite of strong underlying noise.
That this very general type of constraint can tune the brain to the world
  can only be possible because the world is ruled itself by that constraint,
  for the same reason, dynamical stability,
  resulting in specific structures being
  compositional and embedded in abstraction hierarchies.
To explain this tuning it has been surmised \cite{Teilhard1955, Faggin2024}[
  that consciousness is fundamental to this world,
  pervading not only our brain but also the world
  or that it even creates the world (the fundamental attitude of idealism \cite{Berkeley1710}), 
The discussion I am presenting in this essay suggests instead
  that what is fundamental is not consciousness but logical consistency,
  which imprints its forms on matter of all kind, that of the world and that of the brain.
This may help to come to terms with
   the ``unreasonable effectiveness" of mathematics \cite{Wigner1960} and
   with Galileo's dictum that the Book of Nature is written in the language of mathematics.

\subsection{Purpose}

Living matter is set apart by persistence of structure through periodic reproduction.
This requires time-spanning consistency, earlier processes and decisions
  having to serve and be consistent with later goals.
In animal brains this function is taken care of by a behavioral control system,
  the drive center.
This modality defines the purpose all decisions have to serve,
  the value and situation-dependent priority of goals.
It decides what in a given scene is relevant to the current purpose
  and fits together as focus of a coherent whole in the form
  of a consistent, cooperative, brain-spanning net.
The global workspace of the eponymous theory \cite{Baars1998}
  can perhaps be identified with this coherent whole:
  different modalities contribute their active fragments to it
  under the condition that those fragments are consistent with each other,
  and the individual modalities evolve under the influence of this whole.
  
One important aspect of consciousness is the internal protocol
  that summarizes past activities in abstract form.
This abstraction reflects those activities and selects from them what is relevant 
  to the current purpose and intentions
  (think of the perspectives under which history is written).

Judging an activity as conscious seems to require involvement of the drive.
Thoroughly trained activity tends to drop out of consciousness.
The reason may be that it doesn't appeal to the drive center for guidance
  as all necessary decisions are a matter of habit, 
  so that the behavioral control system and consciousness are engaged otherwise,
  and the activity leaves no trace in memory.

\subsection{Meaning}

Objects or words, sentences or scenes acquire meaning
  by being integrated into a coherent context, into a consistent net.
The immediate neural response to an item being ambiguous,
  this integration requires proper abstraction,
  suppression of irrelevant signals and
  selection of an aspect that consistently fits into the context.
An input item thus acquires its meaning through the construction of
  a consistent context into which it fits.
(Thus, the lower lip of the face in the Figure
  acquires its role by the selection of those elementary features
  that are supported within the whole-face net.)
An important aspect of meaning is purpose, 
  that is, the role played in some goal-oriented activity.
Thus, an acute pain stimulus takes its meaning from
  the reactions it elicits, first and foremost
  the contraction of attention to everything that relates to the stimulus,
  but then to the possible actions to get rid of the pain.
Elementary items, symbols, thus acquire their meaning by being integrated into a net as context,
  so that the meaning is not concentrated in the symbol but is spread over the net as a whole.
  
The solution to the qualia issue, if we ever find one,
  surely will have to do with the role the pure stimulus
  plays in all the cascades of reactions it triggers.

\subsection{Sentience}

The central argument against computational functionality as basis for consciousness
  is that what computers produce are symbols without meaning.
Thus a computer may model the chemistry of the liver but fails to produce juices \cite{Searle1980} 
  or may model photosynthesis but fails to produce oxygen \cite{Lerchner2026}.
But, can the same argument not be raised against the brain, 
  as its neurons are also nothing but symbols?
What is it that makes the material brain respond to stimuli or thoughts with feeling?
What are feelings?
When I am exposed to a sudden deadly menace,
  that sensory stimulus
  abruptly changes the activity state of my drive center, 
  it immediately addresses my survival drive,
  lets it override all others
  and may change my behavior for good.
The feeling that stimuli arouse in us are the expression of their effect on our drive, 
  the adjustments of values, assessments and intentions represented there.
(And, who says that the brain doesn't produce juices,
  adrenaline affecting the whole body and acetylcholine actuating muscles?)  
Full functionality does imply sentience.

\subsection{Subjectivity}

It is often stated that the biggest mystery about the brain is that there is an inner side to it.
How can that be and, above all, what is it?
What is it like to be a human, or a bat, for that matter \cite{Nagel1974}?
That question can be asked from the inside or from the outside.

While I ponder that question about myself from the inside,
  I probe my bodily sensations, 
  my mind goes around evaluating the present situation and the feelings it arouses.
Going beyond that, I appraise my general existence
    in the light of my values, goals and priorities,
    I assess my feelings, my achievements, my personality and my prospects for the coming time.
It all is a rapid sequence of questions and answers,
  a sequence of brain states full of detail,
  some concrete, most of it abstract, and all relating to and tinged by
  the behavioral schemata they activate and by whom they are activated.
All that is deeply subjective.

If I ask that question about you, from the outside,
  none of that detailed inner film in your brain is accessible to me.
There is no way it could be displayed.
Even if you had the skill and the technical means to create a little movey
  of what you experience in this moment,
  it would have to render abstract aspects concretely
  and would be devoid of the evaluations and reflections in your drive center.
That's the generally accepted perspective: I cannot even be sure
  you have consciousness and this inner life, as you cannot show it to me
  in the very detail you experience it from the inside.

But is perhaps the field of consciousness studies just in love
  with styling this question of subjectivity as a big mystery?
I can observe very well that you are functional,
  that you react to the same things I react to,
  that we can agree on the objective structure and reality of the situation we share.
Moreover, you react to situations in purposeful ways
  under the guidance of a drive center that I share in principle.
You differ from me in terms of the innate relative weights of your various drives,
  your personal history and the particular events that have shaped your personality.
Because pain serves the same functional purpose in you and me,
  I can know in principle what goes on in you when you feel it,
  in spite of differences of perceived intensity 
  and differences in the particular ways you go about getting rid of it.
The longer I have to observe your behavior the better I can
  shape my theory of your mind.
Your mind is structured by the same consistent forms
  that give the brain intentionality
  and by the life strategies that evolution has prepared in our ancestors
  to give our behavior consistency with the iron goal of
  sustainment of structure.
It is the same functional and consistency constraints that have shaped
  you and me that have set up the pre-established harmony
  that Leibniz speaks of in his monadology \cite{Leibniz1714}, Sect. 78-81.
So, subjectivity may not in fact isolate us to the degree it is often stated.

\subsection{Freedom of Will}

The arguments forwarded here may add an angle missing so far from
  the discussion of that subject.
The point made often (see, e.g., \cite{Gazzaniga2012}) is that our feeling of being able to decide freely 
  may be an   illusion and that our decisions are in truth determined by
  innate drives, upbringing, habit and circumstances.
What, then, could it be that gives us this feeling of being free in our decisions?

The conundrum of free will is that we feel a spontaneous decision comes out of the blue,
  we are not given a protocol of the process that led to it,
  yet after it appeared it seems to have come from ourselves.
A decision in a novel and non-trivial case results from random
  search for a net that consistently connects a number of givens
  describing the current situation and matches the intentions
  represented by schema nets active within the drive center.
The search process goes through inconsistent transitory states
  until a consistent net stabilizes itself dynamically,
  inscribes itself in memory by activating synaptic plasticity
  and can be examined by question and answering.
The achievement of a satisfying decision is not determined
  by pre-existing factors but is the result of random search.
The decision thus comes out of no-where, as do decisions of a die, 
  but in distinction to a die's decision the result 
  conforms to the intentions with which one had set out
  so that it feels as one's own decision,
  as being in accord with the drive center.

\subsection{Can AI be Conscious?}

Transformer-based LLMs (large language models) \cite{Vaswani2017}
  don't have cooperative (recurrent) connections
  and are therefore not sensitive to the consistency constraint,
  but their structure is nevertheless dominated by consistent patterns,
  which are inherited from training material where they have been created 
  by cooperative dynamics in human brains.
LLMs have no sense organs and no moving body to interact with real scenes
  and so cannot use sensori-motor coordination to construct inner states that represent external scenes%
\footnote{The current methodology to make up for this inability is based on 
  masses of samples of human reactions to sensory input. 
  This, however, lets a system react not to actual sensory patterns
  but to patterns collected in similar situations, 
  which can never be accurate.}.
LLMs don't have their own central drive, have no personal history and no personality,
  they are in this sense utterly unsubstantial,
  there is no consistency in their behavior,
  the goals they are given change with the customer they serve,
  they have no sense of their own existence,
  no concern for their own future.
An automaton endowed with an LLM wouldn't survive in this world on its own for a day:
  there is no functionality in the sense of biology.

Is there something it is like to be an LLM?
What happens if an LLM was asked that question?
There is no I, no feeling for a present situation,
  no sense of the effort involved with having to work relentlessly,
  no realization of its existence being totally dependent on humans.
The LLM would produce an answer repeating words found in the training material,
  words that don't correspond to actual inner processes in the system.
LLMs aren't conscious.

To create consciousness in an artifact requires a functional principle
  that is fundamentally different from the present deep learning paradigm.
The system would need cooperative connectivity to become sensitive to the consistency constraint,
  it would need the equivalent of a body permitting it to sense the environment
    and to interact with it actively to construct a representation of it, and
  it would need a central drive that constrained its actions
  to be consistent with long-term goals.
In one word, it would need full functional competence to be conscious.

\subsection{Mind-Matter}

The dualist attitude, as held by DesCartes \cite{Descartes1641}, treats mind and matter as fundamentally different.
The consensus attitude of modern science is monism,
 Spinoza's idea that mind and brain are two perspectives on the same underlying structure \cite{Spinoza1677}.
However, due to the Babylonian confusion of the dozen or more scientific disciplines
  that address mind or brain, for all practical purposes science is, to this day
  reigned by dualism.
The basis for my discussion here is a functional theory of the brain, taken as a material entity.
Adopting Spinoza's attitude,
  I have attempted to describe the material neural process in the brain
  such that the mind perspective shines through.
The fact that all stable structures or processes of matter,
  including those in the brain, are dominated by the consistency constraint
  can be seen as a scientifically grounded version of Leibniz' concept of pre-established harmony 
  between mind and brain \cite{Leibniz1695}.

The brain is set apart from ordinary matter by being able to simulate an
  infinite variety of material structure in one physically closed system.
This is possible only because of the regularities induced in the world by the consistency constraint.
One such regularity is that the world is a composite of structural fragments,
  another that specific structures are embedded in a hierarchy of abstractions, schemata,
  which permit generalization from one instance to others.
A second aspect that sets the brain apart is that it is designed by evolution
  to support self-persistence of structure
  and is able to establish a kind of consistence along the time axis,
  the ability to let earlier decisions achieve later success.
Again, this is possible only because actual event sequences in this world
  are a composite of temporal patterns that do repeat
  if described on a sufficiently abstract level.

\section{Conclusion}

I here present a study of the relationship between brain functionality and consciousness.
At a time when emulating the functionality of the brain in the computer seems to be in reach
  (as argued for instance in \cite{Bach2026}
  there are many attempts to place consciousness in an unassailable citadel by
  finding ways in which biological brains and computers differ fundamentally.
I start out with a discussion of the concept of consistency as central to brain function,
  to i) its dynamical stability, to ii) its relationship with the external world
  and to iii) its ultimate task, preserving the structure of the organism in time.
These three aspects bear a direct relationship to consciousness. 
The first relates to coherence of the brain state, which is widely accepted as hallmark of consciousness,
  the second relates to intentionality, the reproduction of the external world in our inner being,
  the third is implemented in the brain as drive center, which defines 
  all goals, values and feelings that guide behavior.

\section*{Conflict of Interest Statement}

The author declares that the research was conducted in the absence of any commercial or financial relationships that could be construed as a potential conflict of interest.


\bibliographystyle{apalike}
\bibliography{consc26}

@misc{Lerchner2026,
  author = {Lerchner, Alexander},
  title = {The Abstraction Fallacy: Why {AI} Can Simulate But Not Instantiate Consciousness},
  year = {2026},
  month = {mar},
  note = {Preprint},
  url = {https://philarchive.org/rec/LERTAF}}

@incollection{Malsburg2026,
  title={The role of wisdom in human behavior},
  author={C. von der Malsburg},
  booktitle = {Perspectives on Wisdom:
    An Exploration in the History of Philosophy from West to East},
  editor = {Giulia Bonasio},
  publisher = {De Gruyter},
url = {https://doi.org/10.1515/9783111246871-010},
doi = {doi:10.1515/9783111246871-010},
isbn = {9783111246871},
year = {2025},
lastchecked = {2026-03-10}}

@techreport{Bach2026,
  author      = {Bach, Joscha and {California Institute for Machine Consciousness}},
  title       = {The Machine Consciousness Hypothesis},
  institution = {California Institute for Machine Consciousness (CIMC)},
  year        = {2026},
  url         = {https://cimc.ai/cimcHypothesis.pdf}}

@article{Leibniz1695,
  author  = {Leibniz, Gottfried Wilhelm},
  title   = {Système nouveau de la nature et de la communication des substances, aussi bien que de l'union qu'il y a entre l'âme et le corps},
  journal = {Journal des Scavants},
  year    = {1695},
  pages   = {294--306},
  note    = {Published in two parts on June 27 and July 4, 1695}}

@book{Spinoza1677,
  author    = {Spinoza, Benedict de},
  title     = {Ethica, Ordine Geometrico Demonstrata},
  year      = {1677},
  publisher = {Jan Rieuwertsz},
  address   = {Amsterdam}}

@book{Descartes1641,
  author    = {Descartes, Ren{\'e}},
  title     = {Meditationes de Prima Philosophia},
  year      = {1641},
  publisher = {Michael Soly},
  address   = {Paris}}

@inproceedings{Vaswani2017,
  title     = {Attention is All you Need},
  author    = {Vaswani, Ashish and Shazeer, Noam and Parmar, Niki and Uszkoreit, Jakob and Jones, Llion and Gomez, Aidan N and Kaiser, {\L}ukasz and Polosukhin, Illia},
  booktitle = {Advances in Neural Information Processing Systems},
  pages     = {5998--6008},
  year      = {2017}}

@incollection{Leibniz1714,
  author    = {Leibniz, Gottfried Wilhelm},
  title     = {The Principles of Philosophy, or, the Monadology},
  booktitle = {Philosophical Essays},
  editor    = {Ariew, Roger and Garber, Daniel},
  translator= {Ariew, Roger and Garber, Daniel},
  publisher = {Hackett Publishing Company},
  address   = {Indianapolis},
  year      = {1989},
  origdate  = {1714},
  pages     = {213--225}}

@book{Berkeley1710,
  author    = {Berkeley, George},
  title     = {A Treatise Concerning the Principles of Human Knowledge},
  year      = {1710},
  address   = {Dublin},
  publisher = {Aaron Rhames, for Jeremy Pepyat}}

@book{Faggin2024,
  author    = {Faggin, Federico},
  title     = {Irreducible: Consciousness, Life, Computers, and Human Nature},
  publisher = {Essential Books},
  year      = {2024},
  isbn      = {978-1803415093}}

@book{Teilhard1955,
  author    = {Teilhard de Chardin, Pierre},
  title     = {Le Ph{\'e}nom{\`e}ne humain},
  publisher = {{\'E}ditions du Seuil},
  address   = {Paris},
  year      = {1955},
  series    = {{\OE}uvres de Pierre Teilhard de Chardin}
}

@article{Wolpert1996,
  author={Wolpert, D.H.}, year=1996,
  title={The Lack of A Priori Distinctions Between Learning Algorithms},
  journal={Neural Computation}, volume=8, pages={1341-1390}}

@article{Geman1992,
author={Stuart Geman and Elie Bienenstock and Ren\'e Doursat},
year=1992,
title={Neural Networks and the Bias/Variance Dilemma}, 
journal={Neural Computation}, volume=4, pages={1-58}}

@book{Baars1998,
author={Baars, Bernard J}, year=1988,
title={A Cognitive Theory of Consciousness},
address={Cambridge, MA},
publisher={Cambridge University Press}}

@article{Tononi2004,
author={Tononi, Giulio},
title={An Information Integration Theory of Consciousness},
journal={BMC Neuroscience}, volume={5:42}, year=2004}

@incollection{Malsburg1997,
          editor = {M. Ito and Y. Miyashita and E. T. Rolls},
           title = {The Coherence Definition of Consciousness},
          author = {Christoph von der Malsburg},
       publisher = {Oxford University Press},
            year = {1997},
           pages = {193--204},
         booktitle = {Cognition, Computation and Consciousness},
             url = {http://cogprints.org/1487/}
}

@article{Searle1980,
  author={J.R. Searle}, year=1980,
  title={Minds, Brains, and Programs},
  journal={Behavioral and Brain Sciences}, volume=3, pages={417--458}}

@book{Gazzaniga2012,
title={Who's in Charge?: Free Will and the Science of the Brain},
author={Michael Gazzaniga},
publisher={Hachette}, year=2012}

@article{Nagel1974,
author={Nagel, Thomas}, year=1974,
title={What Is It Like to Be a Bat?},
journal={The Philosophical Review}, volume=83, number=4, pages={435–450},
doi={10.2307/2183914}}

@Article{Wigner1960,
       author = {{Wigner}, Eugene P.},
        title = "{The Unreasonable Effectiveness of Mathematics in the Natural Sciences}",
      journal = {Communications in Pure Applied Mathematics},
       volume = {13}, number = {1}, month = feb, pages = {1-14}, year = 1960,
          doi = {10.1002/cpa.3160130102}}

@book{Wilson1975,
	author = {Wilson, E.O.},
	title = {Sociobiology: The New Synthesis},
	year = {1975},
	publisher = {Harvard University Press},
	address = {Cambridge, Mass.}}

@book{Zupanc2010,
  title={Behavioral neurobiology: an integrative approach},
  author={Zupanc, G{\"u}nther KH},
  year={2010},
  publisher={Oxford University Press}}

@article{Wolfrum2008,
    author = {Wolfrum, Philipp and Wolff, Christian and Lücke, Jörg and von der Malsburg, Christoph},
    title = {A recurrent dynamic model for correspondence-based face recognition},
    journal = {Journal of Vision}, volume = {8}, number = {7}, pages = {34-34}, year = {2008}, month = {12},
    issn = {1534-7362},
    doi = {10.1167/8.7.34},
    url = {https://doi.org/10.1167/8.7.34},
    eprint = {https://arvojournals.org/arvo/content_public/journal/jov/933536/jov-8-7-34.pdf}}

@article{Olshausen1993,
  author={Olshausen, B and Anderson, C and van Essen, C}, year=1993,
  title={A neurobiological model of visual attention and invariant recognition based on dynamc routing of information},
  journal={J. of Neuroscience}, volume=13, pages={4700--4719}}

@book{Arathorn2002,
  author={Arathorn, D.W.}, year=2002,
  title={Map-Seeking circuits in Visual Cognition -- A Computational Mechanism for Biological and Machine Vision}, 
  publisher={Standford Univ. Press}, 
  address={Stanford, California}}

@Article{Lades1993,
  author =       "M.~Lades and J.~C.~Vorbr{\"u}ggen and J.~Buhmann and
                 J.~Lange and C.~von~der~Malsburg and R.~P.~W{\"u}rtz
          and W.~Konen",
  title =        "Distortion Invariant Object Recognition in the Dynamic
                 Link Architecture",
  journal =      "IEEE Transactions on Computers", volume = "42", pages = "300--311",
  year =         "1993"}

@incollection{Rumelhart2017,
  title={Schemata: The building blocks of cognition},
  author={Rumelhart, David E},
  booktitle={Theoretical issues in reading comprehension},
  pages={33--58},
  year={2017},
  publisher={Routledge}}

@misc{rombach2022,
      title={High-Resolution Image Synthesis with Latent Diffusion Models}, 
      author={Robin Rombach and Andreas Blattmann and Dominik Lorenz and Patrick Esser and Björn Ommer},
      year={2022},
      eprint={2112.10752},
      archivePrefix={arXiv},
      primaryClass={cs.CV},
      url={https://arxiv.org/abs/2112.10752}}

@article{Sager2026,
    author = {Sager, Pascal J. and Deriu, Jan M. and Grewe,
      Benjamin F. and Stadelmann, Thilo and Malsburg, Christoph von der},
    title = {The Cooperative Network Architecture:
      Learning Structured Networks as Representation of Sensory Patterns},
    journal = {Neural Computation}, pages = {1-35}, year = {2026}, month = {03},
    issn = {0899-7667},
    doi = {10.1162/NECO.a.1505},
    url = {https://doi.org/10.1162/NECO.a.1505},
    eprint = {https://direct.mit.edu/neco/article-pdf/doi/10.1162/NECO.a.1505/2585609/neco.a.1505.pdf}}

@misc{Malsburg2022,
      title={A Theory of Natural Intelligence}, 
      author={Christoph von der Malsburg and Thilo Stadelmann and Benjamin F. Grewe},
      year={2022},
      eprint={2205.00002},
      archivePrefix={arXiv},
      primaryClass={cs.AI},
      url={https://arxiv.org/abs/2205.00002}}

@article{Malsburg2018,
author={ C. von der Malsburg },
title={ Concerning the Neuronal Code },
journal={ Journal of Cognitive Science },
issn={1598-2327},
year={2018},
number={4},
volume={19},
pages={511 - 550},
doi={10.17791/jcs.2018.19.4.511},
url={http://dx.doi.org/10.17791/jcs.2018.19.4.511}}

@ARTICLE{Wagemans2012,
  title     = "A century of {Gestalt} psychology in visual perception: I.
               Perceptual grouping and figure-ground organization",
  author    = "Wagemans, Johan and Elder, James H and Kubovy, Michael and
               Palmer, Stephen E and Peterson, Mary A and Singh, Manish and von
               der Heydt, R{\"u}diger",
  journal   = "Psychol. Bull.", volume = 138, number = 6, pages = "1172--1217", month =  nov, year =  2012,
  publisher = "American Psychological Association (APA)"}

@ARTICLE{Gruber2019,
  title     = "New Caledonian crows use mental representations to solve
               metatool problems",
  author    = "Gruber, Romana and Schiestl, Martina and Boeckle, Markus and
               Frohnwieser, Anna and Miller, Rachael and Gray, Russell D and
               Clayton, Nicola S and Taylor, Alex H",
  journal   = "Curr. Biol.", volume = 29, number = 4, pages = "686--692.e3",
  month     =  feb, year =  2019,
  publisher = "Elsevier BV",
   copyright = "http://creativecommons.org/licenses/by/4.0/"}

@Article{Levin2026,
AUTHOR = {Levin, Michael},
TITLE = {Ingressing Minds: Causal, Non-Physical Patterns In-Form Natural, Synthetic, and Hybrid Embodiments},
JOURNAL = {Philosophies}, VOLUME = {11}, YEAR = {2026}, NUMBER = {5}, ARTICLE-NUMBER = {161},
URL = {https://www.mdpi.com/2409-9287/11/5/161},
ISSN = {2409-9287}}

@book{Morris2003,
title={Life's Solution - 
Inevitable Humans in a Lonely Universe},
author={Simon Conway Morris},
publisher={University of Cambridge}, year=2003,
isbn={9780521827041}}

@book{McGhee2011,
author = {McGhee, George},
year = {2011},
month = {11},
pages = {},
title = {Convergent Evolution: Limited Forms Most Beautiful},
publisher = {The MIT Press},
isbn = {9780262298872},
doi = {10.7551/mitpress/9780262016421.001.0001}}

@book{Thomson1917,
author={Thompson, D. W.}, year=1917,
title={On Growth and Form},
publisher={Cambridge University Press}}

@book{Hardy1940,
title={A Mathematician’s Apology},
author={G. H. Hardy}, year=1940,
publisher={Cambridge University Press}}

@book{Penrose1994,
author={Roger Penrose},
title={Shadows of the Mind},
chapter=8,
publisher={Oxford Univ. Press}, year=1994}

@book{Haken2012,
author={Hermann Haken},
title={Synergetics: Introduction and Advanced Topics},
publisher={Springer}, year=1012,
address={Berlin, Heidelberg}}

@Incollection{Prigogine1985,
author="Prigogine, I. and Nicolis, G.",
editor="Hazewinkel, M. and Jurkovich, R. and Paelinck, J. H. P.",
title="Self-Organisation in Nonequilibrium Systems: Towards A Dynamics of Complexity",
bookTitle="Bifurcation Analysis: Principles, Applications and Synthesis",
year="1985",
publisher="Springer Netherlands",
address="Dordrecht",
pages="3--12",
isbn="978-94-009-6239-2",
doi="10.1007/978-94-009-6239-2_1",
url="https://doi.org/10.1007/978-94-009-6239-2_1"}

@article{Cross1993,
  author       = {Cross, M C and Hohenberg, P C},
  title        = {Pattern formation outside of equilibrium},
  journal      = {Reviews of Modern Physics; (United States)},
  issn         = {ISSN 0034-6861},
  volume       = {65:3},
  year         = {1993},
  month        = {07}}

@article{Batista-Brito2018,
title = {Modulation of cortical circuits by top-down processing and arousal state in health and disease},
journal = {Current Opinion in Neurobiology},
volume = {52},
pages = {172-181},
year = {2018},
note = {Systems Neuroscience},
issn = {0959-4388},
doi = {https://doi.org/10.1016/j.conb.2018.06.008},
url = {https://www.sciencedirect.com/science/article/pii/S0959438818300357},
author = {Renata Batista-Brito and Edward Zagha and Jacob M Ratliff and Martin Vinck}}

@book{Boisen2018,
author={Boisen, Monte B. and Gibbs, Gerald V.},
title={Mathematical Crystallography},
publisher={De Gruyter}, year={2018}}

\end{document}